\documentclass[%
 reprint,
 amsmath,amssymb,
 aps,
]{revtex4-2}

\usepackage{graphicx}
\usepackage{dcolumn}
\usepackage{bm}
\usepackage{amsfonts,amsthm,makeidx} 
\usepackage{txfonts}
\usepackage{helvet}
\usepackage{rotating}
\usepackage{xcolor}
\usepackage[normalem]{ulem} 
\newcommand{\rev}[1]{\textcolor{red}{#1}} 
\newcommand{\blu}[1]{\textcolor{blue}{#1}} 
\newcommand{\delb}[1]{\textcolor{blue}{\sout{#1}}} 
\newcommand{\grn}[1]{\textcolor{green!50!black}{#1}} 
\usepackage{mathtools,slashed}
\usepackage{epstopdf}
\usepackage{xspace}
\usepackage{hyperref} 
\hypersetup{
    colorlinks=true,
    linkcolor=teal, 
    filecolor=magenta,
    urlcolor= cyan,
    citecolor= red,
    pdftitle={Sensitivity to a critical point within the QVdW-HRG model}, 
    pdfpagemode=FullScreen,
    pdfauthor={Rodrigo Garc\'ia Forment\'i Mendieta, Eleazar Cuautle} 
    }

\begin{document}
\newcommand{\gev}{\ensuremath{{\rm GeV}}\xspace}
\newcommand{\tev}{\ensuremath{{\rm TeV}}\xspace}
\newcommand{\pmev}{\ensuremath{{\rm MeV}}\xspace}
\newcommand{\mev}{\ensuremath{{\rm MeV}/c}\xspace}
\newcommand{\auau}{\ensuremath{\rm Au\!+\!Au}\xspace}
\newcommand{\nica}{\ensuremath{\rm{NICA}}\xspace}
\newcommand{\rhic}{\ensuremath{\rm{RHIC}}\xspace}
\newcommand{\sps}{\ensuremath{\rm{SPS}}\xspace}
\newcommand{\lhc}{\ensuremath{\rm{LHC}}\xspace}
\newcommand{\fair}{\ensuremath{\rm{FAIR}}\xspace}
\newcommand{\alice}{\ensuremath{\rm{ALICE}}\xspace}
\newcommand{\mpdnica}{\ensuremath{\rm{MPD-NICA}}\xspace}
\newcommand{\naexp}{\ensuremath{\rm{NA49}}\xspace} 
\newcommand{\start}{\ensuremath{\rm{STAR}}\xspace}
\newcommand{\ags}{\ensuremath{\rm{AGS}}\xspace}
\newcommand{\qgp}{\ensuremath{\rm{QGP}}\xspace}
\newcommand{\s}{\ensuremath{\rm{S}}\xspace}
\newcommand{\q}{\ensuremath{\rm{Q}}\xspace}
\newcommand{\ba}{\ensuremath{\rm{B}}\xspace}
\newcommand{\qcd}{\ensuremath{\rm{QCD}}\xspace}
\newcommand{\lqcd}{\ensuremath{\rm{LQCD}}\xspace}
\newcommand{\ce}{\ensuremath{\rm{CE}}\xspace}
\newcommand{\gce}{\ensuremath{\rm{GCE}}\xspace}
\newcommand{\mce}{\ensuremath{\rm{MCE}}\xspace}
\newcommand{\hrg}{\ensuremath{\rm{HRG}}\xspace}
\newcommand{\ihrg}{\ensuremath{\rm{Ideal-HRG}}\xspace}
\newcommand{\qvdw}{\ensuremath{\rm{QVdW}}\xspace}
\newcommand{\qvdwl}{\ensuremath{\rm{QVdW_L}}\xspace} 
\newcommand{\qvdwbw}{\ensuremath{\rm{QVdW-BW}}\xspace}
\newcommand{\xixit}{\ensuremath{\rm{\chi_B^3/\chi_B^2}}\xspace}
\newcommand{\xixic}{\ensuremath{\rm{\chi_B^4/\chi_B^2}}\xspace}
\newcommand{\fmc}{\ensuremath{{\rm fm^3}}\xspace}
\newcommand{\thermal}{\ensuremath{\rm{THERMAL-FIST}}\xspace}
\preprint{APS/123-QED}

\title{\textbf{ Sensitivity to a critical point within the QVdW-HRG model}}

\author{Rodrigo García Formentí Mendieta}
\author{Eleazar Cuautle}%
 \email{rgformenti@ciencias.unam.mx, \\ecuautle@nucleares.unam.mx}
\affiliation{%
 Instituto de Ciencias  Nucleares, Universidad Nacional Autónoma de México,  Ciudad de México 04510,  México.
}%

\date{\today}

             \begin{abstract}

We compute the third-to-second and fourth-to-second-order baryon-number susceptibility ratios along the freeze-out line based on an analysis of STAR data.
Our study assumes that the system created in Au+Au collisions can be described by the ideal hadron resonance gas model without interactions and by the Quantum van der Waals model with interaction parameters.
We find a strong dependence of the susceptibility ratio on how close the freeze-out line is to the critical point, especially in a Quantum van der Waals description.
Additionally, we investigate how sensitive the susceptibility ratios are to different proxies for the net baryon number. This analysis considered two interaction strengths, used consistently throughout: parameters fixed by the ground-state properties of nuclear matter, and parameters constrained by fits to lattice-\qcd thermodynamic quantities, allowing us to explore the critical point of the model in different regions of the phase diagram. These results show qualitative agreement with available STAR data. Both cases analyzed indicate that when the net baryon number includes more baryons than protons, it increases the sensitivity to the critical point of the studied model, although experimentally reconstructing the total baryon number is more complicated.

\end{abstract}

\maketitle

\section{Introduction} 
Quantum Chromodynamics (\qcd) is the fundamental theory that describes the strong interaction and the behavior of strongly interacting matter. Theoretical studies indicate that under extreme temperature or baryon-density conditions, nuclear matter undergoes a phase transition from a hadronic gas to a deconfined quark-gluon plasma (QGP)~\cite{Cabibbo:1975ig}.  Lattice \qcd (\lqcd) predicts a crossover at vanishing chemical potential~\cite{Aoki:2006we}, while effective models predict a first-order transition at high baryon chemical potential ($\mu_B$), with a critical point on the transition line. Direct lattice-QCD calculations at large real baryon chemical potential are hindered by the fermion sign problem~\cite{Danzer_2009}. Finite-density information can nevertheless be obtained in a limited region using Taylor expansion, analytic continuation from imaginary chemical potential and related methods, while the large-$\mu_B$ region relevant to a possible critical point remains challenging. Effective models are therefore used to explore this region. Different models predict different critical points~\cite{Stephanov:2024xkn}, so an experimental and theoretical search for the \qcd critical point is needed, as was discussed in a recent theoretical and experimental review~\cite{Pandav:2022xxx}.  It discusses the relation between conserved-charge susceptibilities, measured net-particle cumulants, experimental corrections, noncritical effects, and theoretical interpretation. 
One way to proceed is to calculate  the generalized susceptibility ($\chi_n^X$)  of the order $n$ associated with a conserved charge ($X$), defined as:
\begin{equation}
    \chi_n^X=\frac{\partial^n(p/T^4)}{\partial(\mu_X/T)^n}.
\end{equation}
These susceptibilities are proportional to a power of the correlation length, which diverges near the critical point~\cite{Stephanov:2008qz}. The susceptibilities can be measured in experiments by their relation to the fluctuation of conserved charges, which can be quantified using statistical cumulants ($C_n^X$) such as~\cite{Stephanov:2008qz}
\begin{equation}
    C_n^X= VT^3 \chi_n^X,
\end{equation}
allowing the generalized susceptibility to be a useful observable 
that can be calculated in theoretical models and measured in experiments through the cumulants. This relation holds for a grand-canonical system in the thermodynamic limit; measured cumulants are, in addition, affected by finite acceptance, global conservation laws, detection efficiency, volume fluctuations, and other effects.\\
The cumulants are relevant observables to search for criticality in a system like the one created in heavy-ion collisions. The beam-energy dependence of net-proton cumulants in the range $\sqrt{s_{NN}}=7.7$--$200$ \gev was first measured by STAR in BES-I~\cite{STAR:2013gus}. The STAR experiment has recently reported its results from beam energy scan (BES) I and II on the higher-order cumulants of the net-proton distribution and their ratios~\cite{STAR:2025zdq, STAR:2025ydk}. They observed a nonmonotonic collision-energy dependence of $C_4/C_2$ for net protons measured in central \auau collisions from BES-I ~\cite{STAR:2020tga} and a flat energy dependence for peripheral collisions. Fixed-target measurements at $\sqrt {s_{NN}}= 3$ \gev were also consistent with a hadronic regime strongly affected by baryon number conservation~\cite{STAR:2021fge}.
The $C_4/C_2$ measurements for net protons in 0–5\% collisions show a minimum around 19.6 \gev, with a deviation significance of $\sim 2–5 \sigma$ ~\cite{STAR:2025zdq}. A minimum in $C_4/C_2$ with respect to a noncritical baseline is expected to be a characteristic feature of the signature associated with a critical point in the QCD phase diagram.

The cumulant ratios $C_5/C_1$ and $C_6 /C_2$ of net protons have been measured in BES-I and BES-II 
~\cite{STAR:2022vlo,STAR:2025ydk}; in 0--40\% central collisions, $C_6/C_2$ shows a progressively negative trend with decreasing collision energy, while it is positive at $\sqrt{s_{NN}}=3$~\gev, and the negative values are consistent with lattice \qcd calculations for $\mu_B\lesssim110$~MeV, which include the crossover transition~\cite{STAR:2022vlo}.
These measurements constrain baryon number fluctuations and offer valuable insights into the QCD phase structure.

 The Hadron Resonance Gas (HRG) model~\cite{Hagedorn:1965st} has proven to be a useful framework for describing the thermodynamics of the hadronic phase and provides a baseline for the interpretation of experimental data \cite{Vovchenko:2017zpj}. Although the ideal HRG model successfully reproduces lattice \qcd results at vanishing baryon chemical potential, it does not incorporate critical phenomena. Extensions of the model, such as including quantum van der Waals interactions (\qvdw), allow it to describe liquid-gas first-order phase transitions and a critical point~\cite{Vovchenko:2015vxa}. The QvdW model was also used to determine susceptibility ratios and the nuclear critical point at $ T \sim 20$ MeV and $\mu_B \sim 900$ MeV~\cite{Poberezhnyuk:2019pxs}. When the van der Waals parameters are instead constrained by lattice-\qcd thermodynamics, the critical point of the model shifts to higher temperature and lower $\mu_B$~\cite{Vovchenko:2016rkn,Samanta:2017yhh}.

In this work, we analyze the sensitivity to a critical point in the QvdW-HRG model using susceptibility ratios. The novel aspects with respect to previous QvdW-HRG studies~\cite{Poberezhnyuk:2019pxs,Samanta:2017yhh} are: (i) the two interaction sets, nuclear matter and lattice \qcd, are used consistently from the beginning, {\it i.e.}, the freeze-out line is extracted from STAR data separately for the ideal HRG and for each \qvdw parameter set; (ii) the uncertainty of each freeze-out line is propagated to the susceptibility ratios, and hypothetical trajectories are used to quantify how the ratios change as the freeze-out line approaches the critical point of the model; (iii) the ratios are computed for different net-baryon proxies; and (iv) the resulting cumulant ratios are compared qualitatively with the STAR net-proton measurements.

The work is presented as follows:
Section~\ref {Sec-HRM} discusses the HRG model with and without van der Waals interactions, and the two interaction sets. Section~\ref{Sec-FO} describes the fit of the data to obtain the freeze-out line, its parametric form and its propagated errors. In section~\ref{Sec-ChiRatio},  we focus on the behavior of susceptibility ratios ($\chi_3^B/\chi_2^B$, $\chi_4^B/\chi_2^B$) across the \qcd phase diagram and along the different chemical freeze-out lines, evaluating their sensitivity to critical effects.
In section~\ref{Sec-BApproach}, we present the role of different experimental proxies for the baryon number and their impact on the behavior of the susceptibility ratios: $\chi_3 /\chi_2$ and $\chi_4/\chi_2$  associated with baryon charge, and compare the resulting cumulant ratios with STAR data. Finally, section~\ref{Sec-Conclusion} draws conclusions and remarks.

\section{Hadron Resonance Gas model}\label{Sec-HRM}
The Hadron Resonance Gas model (\hrg) describes strongly interacting matter in the hadronic phase. This model reproduces important results from \lqcd calculations at $\mu_B=0$. \hrg is a statistical thermodynamic model in which resonances are treated as distinct particles. The partition function ($Z$) of the system in the Grand Canonical Ensemble (\gce) is calculated as the sum of the ideal gas partition functions for all hadrons and resonances listed by the Particle Data Group (PDG) \blu{\cite{ParticleDataGroup:2024cfk}}
\begin{equation}
\log Z(T,V,\mu)=\sum_{i\in\operatorname{PDG}}\pm\frac{Vg_i}{2\pi^2}\int_0^\infty dpp^2\log(1\pm e^{-(E_i-\mu_{\blu{i}})/T})
\end{equation}
where the upper sign ($+$) corresponds to fermions and the lower sign ($-$) to bosons. Here, $g_i$ is the degeneracy factor, $E_i$ is the energy, and  $\mu_i$ is the chemical potential, given by:
\begin{equation}\label{Potentials}
E_i=\sqrt{p^2+m^2_i},\quad \mu_i= B_i\mu_B+S_i\mu_S+Q_i\mu_Q,
\end{equation}
{\it i.e.}, the chemical potential of particle $i$ is the sum of the independent chemical potentials $\mu_B$, $\mu_S$, and $\mu_Q$ corresponding to the conservation of baryon number ($B$), strangeness ($S$), and electric charge ($Q$), respectively. With the partition function defined, all thermodynamic variables can be calculated. The ideal \hrg model does not contain a phase transition. To generate a nontrivial interaction-driven phase structure, attractive and repulsive van der Waals interactions (\qvdw) are introduced. To do this, we made the following changes in the pressure:
\begin{equation} \label{QvdWp}
p(T,\mu)=\sum_{i} p_i^{\operatorname{ideal}}(T,\mu_i^*)-\sum_{ij} a_{ij}n_i n_j,
\end{equation}
with particle number densities $n_i$, satisfying
\begin{equation}\label{eq:QvdWnj}
\sum_j [\delta_{ij}+b_{ij} n_i^{\operatorname{ideal}}(T,\mu_i^*)]n_j=n_i^{\operatorname{ideal}}(T,\mu_i^*),
\end{equation}
and shifted chemical potentials $\mu_i^*$ given by
\begin{equation}
\mu_i^*+\sum_j b_{ij} p_j^{\operatorname{ideal}}(T,\mu_j^*)-\sum_j(a_{ij}+a_{ji})n_j=\mu_i.
\end{equation}
The parameters $a_{ij}$ correspond to attractive van der Waals interactions between hadrons $i$ and $j$, while $b_{ij}$ corresponds to repulsive interactions. The same parameters $a$ and $b$ are used for all baryon-baryon pairs and for all antibaryon-antibaryon pairs; baryon-antibaryon interactions and interactions involving mesons are not included. The \qvdw model exhibits a liquid-gas first-order phase transition that ends at a critical point, which we call the \qvdw critical point. Table~\ref{table:sets} summarizes the two sets of \qvdw parameters used in this work.
The first set, $a_{ij}=0.329$ \gev\,\fmc and $b_{ij}=3.42$~\fmc, reproduces the ground state of symmetric nuclear matter~\cite{Vovchenko:2015vxa,Redlich_2016}; we refer to it as \qvdw (nuclear matter). The second set, $a_{ij}=1.250$ \gev\,\fmc and $b_{ij}=5.75$~\fmc, was obtained by fitting the QvdW-HRG model to lattice-\qcd thermodynamics at $\mu_B=0$~\cite{Vovchenko:2016rkn}; we refer to it as \qvdwl (lattice). We use both sets in all steps of the analysis: extracting the freeze-out line, generating phase-diagram maps, constructing hypothetical trajectories, defining proxies, and comparing with data. The critical point of each set, listed in Table~\ref{table:sets}, was computed with the same conditions used for the freeze-out analysis ($S=0$, $Q/B=0.4$, Sec.~\ref{Sec-FO}); it therefore differs slightly from the values reported for pure nuclear matter~\cite{Vovchenko:2015vxa} or obtained in Ref.~\cite{Samanta:2017yhh} with the lattice parameters. We stress that both are critical points of the model, not the \qcd critical point~\cite{Samanta:2017yhh}.

We assume that, at chemical freeze-out, the system created in heavy-ion collisions is in chemical equilibrium and is characterized by a temperature $T$, a volume $V$, and the chemical potentials $\mu_B$, $\mu_Q$, and $\mu_S$, with the chemical potential of each species given by Eq.~\eqref{Potentials}. Whether the fireball reaches chemical and thermal equilibrium, particularly at low collision energies, remains under discussion~\cite{Gupta:2022phu}; therefore, read the results below as an equilibrium baseline.

\section{Chemical freeze-out}\label{Sec-FO}
Our analysis of the medium created in \auau collisions assumes fixed electric-to-baryon charge $Q/B=0.4$ and strangeness $S=0$.
The calculations were performed with the Thermal-FIST package ~\cite{Thermal-FIST} and the PDG 2025 particle list ~\cite{ParticleDataGroup:2024cfk}. We use a radius of 6~fm, considered as the average for central collisions~\cite{Rodriguez:2026nfe}
 and the two sets of van der Waals parameters of Table~\ref{table:sets}. Since the susceptibility ratios are intensive, they do not depend on the volume in the grand canonical ensemble; the radius only enters through the fit of the yields. The freeze-out line was found using data from the STAR collaboration, from Au+Au collisions (0--5\% centrality) at $\sqrt{s_{NN}}$ equal to  7.7, 11.5, 14.5, 19.6, 27, 39, 54.4, 62.4, and 200 \gev~\cite{Adamczyk_2017, STAR:2019bjj, STAR:2019vcp, Abelev_2009, Aggarwal_2011}\blu{\cite{STAR:2025ihp}}.

We utilized the following parameterizations~\cite{Braun_Munzinger_2002, Cleymans_2006} for the baryon chemical potential  and temperature ($T$) as functions of the collision energy

\begin{equation}\label{eq:freeze2}
\mu_B(\sqrt{s_{NN}})=\frac{a}{1+b\sqrt{s_{NN}}}, \quad T(\mu_B)=c-d\mu_B^2-e \mu_B^4,
\end{equation}
where the parameter $a$ is the limiting value of $\mu_B$ for $\sqrt{s_{NN}}\to0$, {\it i.e.}, it sets the scale of $\mu_B$ at low collision energies
the parameter $c$ indicates the freeze-out temperature at $\mu_B=0$, and $d$ and $e$ control the fall of the freeze-out line. The particles used as input in the Thermal-FIST package from the STAR data were: $\pi^\pm,$ $K^\pm,$ $p$, $\overline{p},$ $\Lambda,$ $\overline{\Lambda}$, and $\Xi^\pm$. Resonances are treated with finite widths through the Breit-Wigner distribution (labeled BW), as opposed to zero-width resonances. The fitted parameters are in Table~\ref{table:fit-params}; the quoted uncertainties are the square roots of the diagonal elements of the covariance matrix of each fit, and the full covariance matrix is used to propagate the uncertainty of the freeze-out line to all the derived quantities. Throughout this work, the bands correspond to $1.5\sigma$.

\begin{table*}
\caption{\label{table:fit-params} Parameters for the chemical freeze-out line parametrization, Eq.~\eqref{eq:freeze2}, using Ideal \hrg and \qvdw with the two interaction sets of Table~\ref{table:sets}.}
\begin{ruledtabular}
\begin{tabular}{cccccc}
Model& $a$ [\gev]& $b$ [\gev$^{-1}$]& $c$ [\gev]& $d$ [\gev$^{-1}$]& $e$ [\gev$^{-3}$]\\\hline

\ihrg, BW& 1.219 $\pm$ 0.207 & 0.262 $\pm$ 0.057 & 0.1600 $\pm$ 0.0011& 0.034 $\pm$ 0.049& 0.427 $\pm$ 0.295\\
\qvdw (nuclear), BW& 0.791 $\pm$ 0.122 & 0.110 $\pm$ 0.029 & 0.1751 $\pm$ 0.0029& 0.140 $\pm$ 0.102& 0.157 $\pm$ 0.522\\

\qvdwl (lattice), BW& 0.627 $\pm$ 0.103 & 0.092 $\pm$ 0.029 & 0.1741 $\pm$ 0.0023& 0.282 $\pm$ 0.036& 0.0004 $\pm$ 0.048\\
 \end{tabular}
\end{ruledtabular}
\end{table*}

\begin{table*}
\caption{\label{table:sets} Summary of the two \qvdw parameter sets and of the critical points they generate for $S=0$ and $Q/B=0.4$. The last column gives the value of the parameter of Eq.~\eqref{eq:freeze2} for which a hypothetical trajectory passes through the critical point (Sec.~\ref{Sec-ChiRatio}); the other parameters are kept at their fitted values. The first critical point is the nuclear liquid-gas critical point; the second is the critical point of the QvdW-HRG model with lattice-constrained parameters. Neither is the conjectured \qcd critical end point.}
\begin{ruledtabular}
\begin{tabular}{lccccc}
Set & $a_{ij}$ [\gev\,fm$^3$] & $b_{ij}$ [fm$^3$] & $T_c$ [MeV] & $\mu_{B,c}$ [MeV] & Trajectory through the CP\\\hline
\qvdw (nuclear matter)~\cite{Vovchenko:2015vxa} & 0.329 & 3.42 & 19.0 & 914.8 & $e\simeq0.0557$ \gev$^{-3}$ (fit: $0.157\pm0.522$)\\
\qvdwl (lattice \qcd)~\cite{Vovchenko:2016rkn} & 1.250 & 5.75 & 58.2 & 733.8 & $d\simeq0.215$ \gev$^{-1}$ (fit: $0.282\pm0.036$)\\
 \end{tabular}
\end{ruledtabular}
\end{table*}

\begin{table}
\caption{\label{table:tray} Hypothetical trajectories of Figs.~\ref{fig:MOF_ChiB.png} and~\ref{fig:Exp_Chi_2_m.png}: varied parameter, minimum distance $d_{\rm min}$ to the critical point of the model in the $(\mu_B,T)$ plane, and point of closest approach $(\mu_B,T)_{\rm min}$. The first row of each set ($^*$) is the fitted line.}
\begin{ruledtabular}
\begin{tabular}{lccc}
Set & Parameter & $d_{\rm min}$ [MeV] & $(\mu_B,T)_{\rm min}$ [MeV]\\\hline
\qvdw & $e=0.157^*$ & 80.5 & (836.6, 0.0)\\
 & $e=0.085$ & 18.3 & (906.5, 2.7)\\
 & $e=0.065$ & 6.0 & (912.3, 13.5)\\
 & $e=0.058$ & 1.5 & (914.2, 17.6)\\
 & $e=0.0557$ & 0.0 & (914.8, 19.0)\\
 & $e=0.053$ & 1.7 & (915.4, 20.6)\\
 & $e=0.050$ & 3.7 & (916.1, 22.4)\\
 & $e=0.045$ & 7.0 & (917.3, 25.4)\\
 & $e=0.035$ & 13.6 & (919.4, 31.7)\\\hline
\qvdwl & $d=0.282^*$ & 33.6 & (721.1, 27.2)\\
 & $d=0.255$ & 20.2 & (726.7, 39.3)\\
 & $d=0.235$ & 10.2 & (730.4, 48.6)\\
 & $d=0.225$ & 5.1 & (732.2, 53.4)\\
 & $d=0.219$ & 2.1 & (733.1, 56.3)\\
 & $d=0.215$ & 0.0 & (733.8, 58.2)\\
 & $d=0.211$ & 2.1 & (734.4, 60.2)\\
 & $d=0.205$ & 5.2 & (735.2, 63.2)\\
 & $d=0.185$ & 15.6 & (737.9, 73.3)\\
 \end{tabular}
\end{ruledtabular}
\end{table}

\begin{figure}[!h]
\includegraphics[width=1.\linewidth]{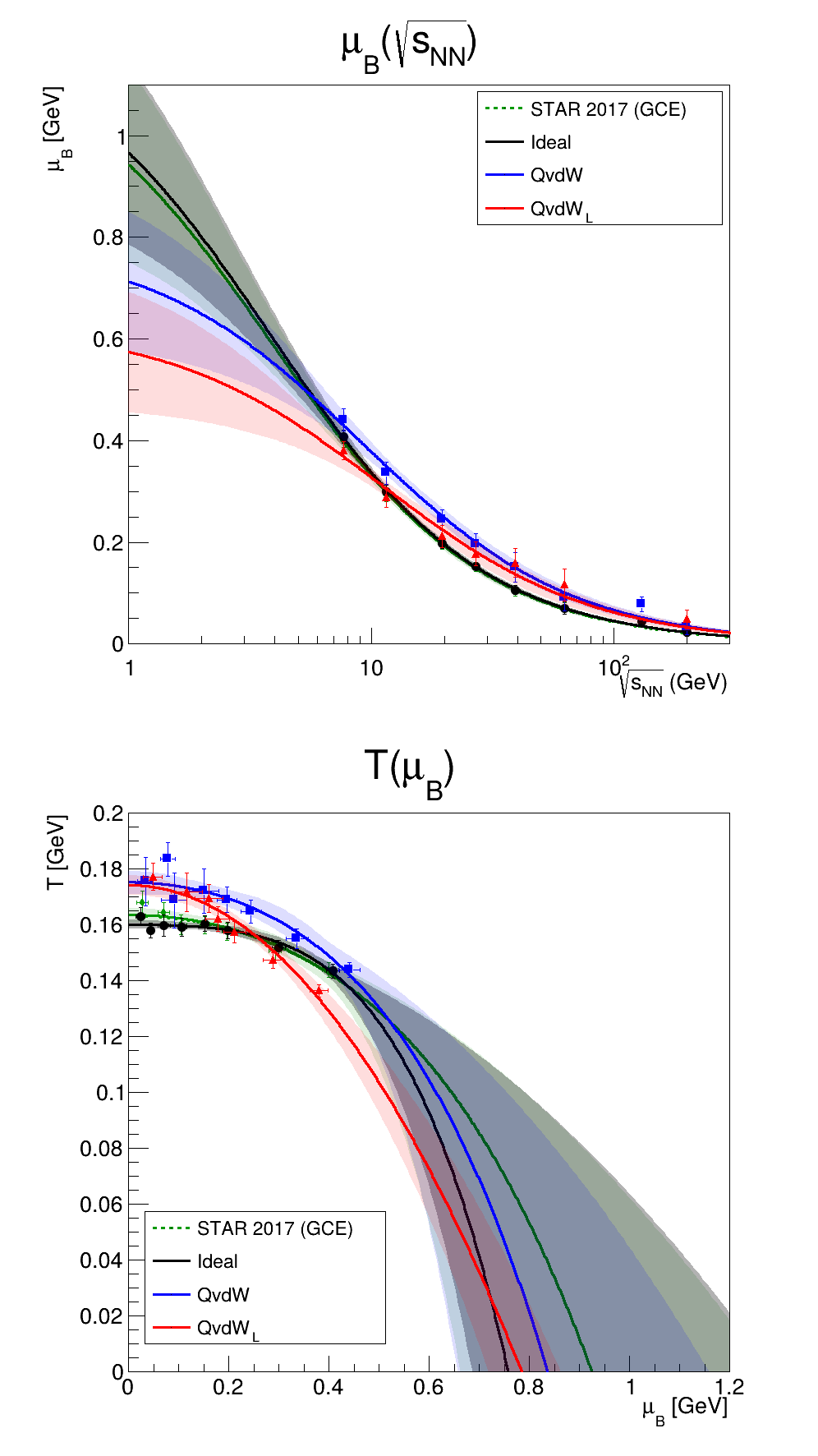}
\caption{Chemical freeze-out line fit. Baryon chemical potential, $\mu_B$, as a function of collision energy (top), and temperature, as a function of $\mu_B$ (bottom)\rev{ }for \hrg with and without QvdW interactions (nuclear-matter and lattice sets). Bands: $1.5\sigma$ uncertainty of the parametrization. STAR data for 0--5\% central \auau collisions at $7.7\leq\sqrt{s_{NN}}\leq200$~\gev; the lines are constrained by the data only up to $\mu_B\approx0.38$--$0.44$~GeV and are extrapolations beyond.}\label{freezeout}
\end{figure}

Figure~\ref{freezeout} shows the baryon chemical potential, $\mu_B$ (top), and temperature (bottom) extracted from an analysis of multiplicity data from STAR, using the \hrg model without interactions (with the legend Ideal), and with van der Waals interactions (with the legend QvdW for the nuclear-matter set and QvdW$_\mathrm{L}$ for the lattice set). The points are the freeze-out parameters obtained at each collision energy for each model; the solid lines are the parametrizations of Eq.~\eqref{eq:freeze2} with the parameters in Table~\ref{table:fit-params}; and the bands show the $1.5\sigma$ uncertainty. The dotted line corresponds to the grand-canonical freeze-out parameters reported by STAR~\cite{Adamczyk_2017}. The data constrain the freeze-out line only up to $\mu_B\approx 0.38$--$0.44$ \gev ($\sqrt{s_{NN}}=7.7$  freeze-out points; the parametrizations give $\mu_B\approx0.37$--$0.43$~\gev at this energy); at larger $\mu_B$ the lines are extrapolations, and their bands widen accordingly. Recent results show that the ideal or interacting model used to extract freeze-out parameters and consequently thermodynamic observables is sensitive to other parameters, such as strangeness suppression factor, as discussed elsewhere~\cite{Rodriguez:2026nfe}.

As observed, the freeze-out line depends on the model. The interacting models give a higher temperature at $\mu_B=0$, $c=175.1$ and $174.1$~MeV for the nuclear-matter and lattice sets, respectively, compared with $c=160.0$~MeV for the ideal \hrg. The higher temperature 
most likely reflects the baryon-baryon interactions, which modify the baryon densities, so a higher temperature is needed to reproduce the measured yields. Therefore, the freeze-out parameters obtained with the \qvdw model at high energies (low $\mu_B$) should be taken with caution. At the lowest measured energy, which is the most relevant for the search for the critical point, the differences are smaller: at $\sqrt{s_{NN}}=7.7$ \gev the parametrizations give $T\approx 143$, $144$, and $136$~MeV for the ideal, nuclear-matter, and lattice cases, respectively. At low collision energies, the three $\mu_B$ parametrizations separate: the asymptotic value $a$ decreases from 1.22~GeV (ideal) to 0.79~GeV (nuclear matter) and 0.63~GeV (lattice). Consequently, the largest $\mu_B$ that can be reached at a physical collision energy, $\sqrt{s_{NN}}\geq 2m_N\simeq1.9$ \gev, is $\mu_B\approx ~ 0.81$, $0.65$ and $0.53$~GeV for the three models; larger values of $\mu_B$ along the lines are not accessible with these parametrizations. The main difference between the models is the baryon interaction, which changes the thermodynamic properties of the system.

The thermalization of the matter created in relativistic heavy ion collisions has been investigated~\cite{Gupta:2022phu}, with the suggestion that for energy less than 27 \gev the fireballs may not have attained thermal and chemical equilibrium; as far as higher-order cumulants are concerned, this region remains open for critical point searches. The equilibrium susceptibilities computed below should therefore be regarded as a baseline in that region, not as a complete description of the measured fluctuations.

\section{Susceptibilities and phase diagram}\label{Sec-ChiRatio}
Using the \hrg model with and without interactions, we can calculate generalized susceptibilities as derivatives of the partition function.

\begin{figure*}[!hbt]\centering
\includegraphics[width=0.95\linewidth]{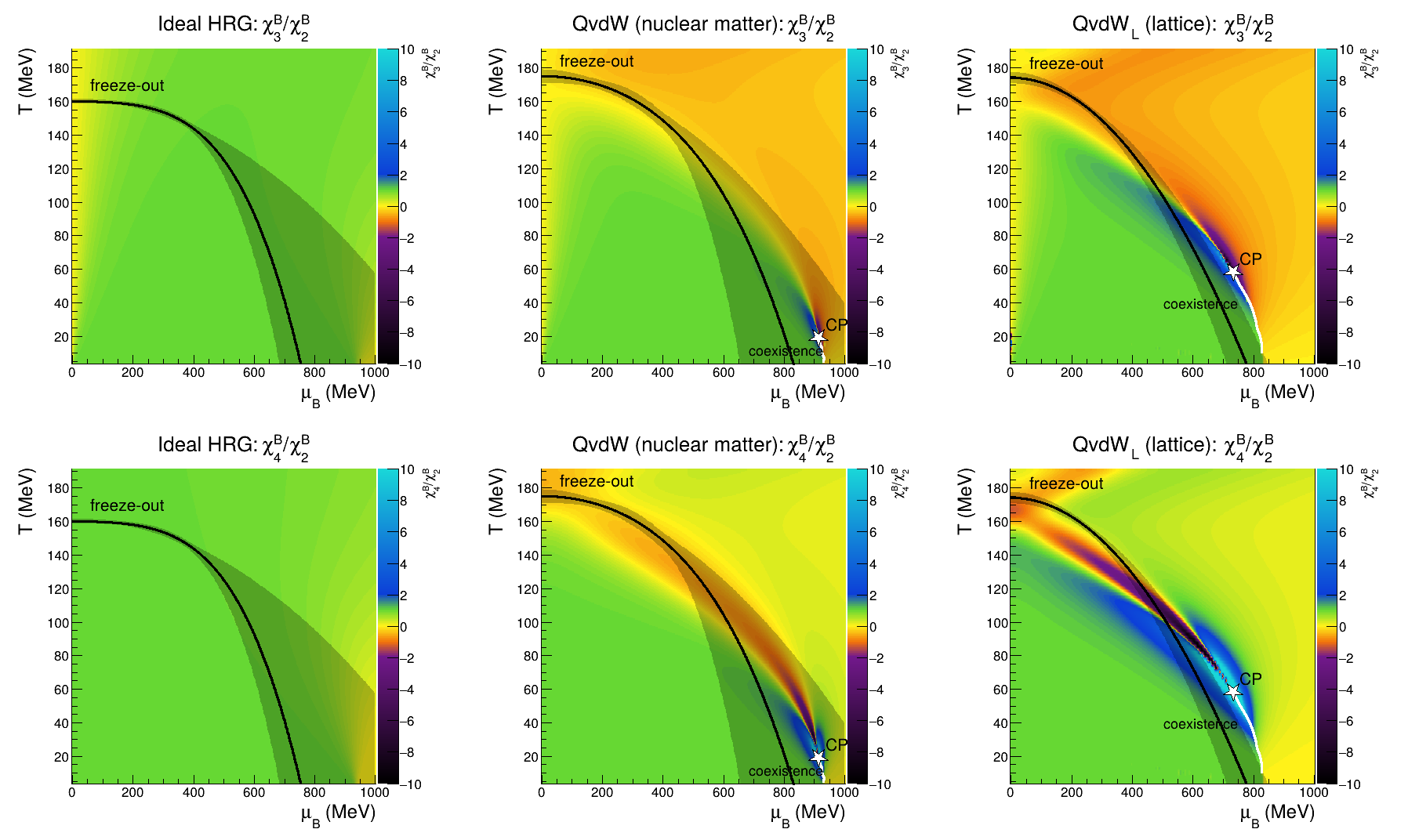}
\caption{Contour \blu{maps} \delb{lines} of generalized susceptibility ratios, $\chi_B^3/\chi^2_B$ (top) and $\chi_B^4/\chi^2_B$ (bottom) on the \qcd phase diagram for \ihrg (left column), \qvdw with the nuclear-matter set (middle column) and \qvdwl with the lattice set (right column). Freeze-out line in black, with its $1.5\sigma$ band (shaded). The star marks the critical point of the model and the white line the first-order coexistence line\blu{.}}
\label{fig:3d_chib_2.png}  
\end{figure*}
Figure~\ref{fig:3d_chib_2.png} shows the contour levels of the susceptibility ratios,
\xixit and \xixic, respectively, both associated with baryon charge. We compute these with ideal \hrg (\ihrg) in the left column and with van der Waals interactions for the nuclear-matter (\qvdw, middle column) and lattice (\qvdwl, right column) sets.

\begin{figure}[!hbt]\includegraphics[width=1.\linewidth,height=0.9\textheight,keepaspectratio]{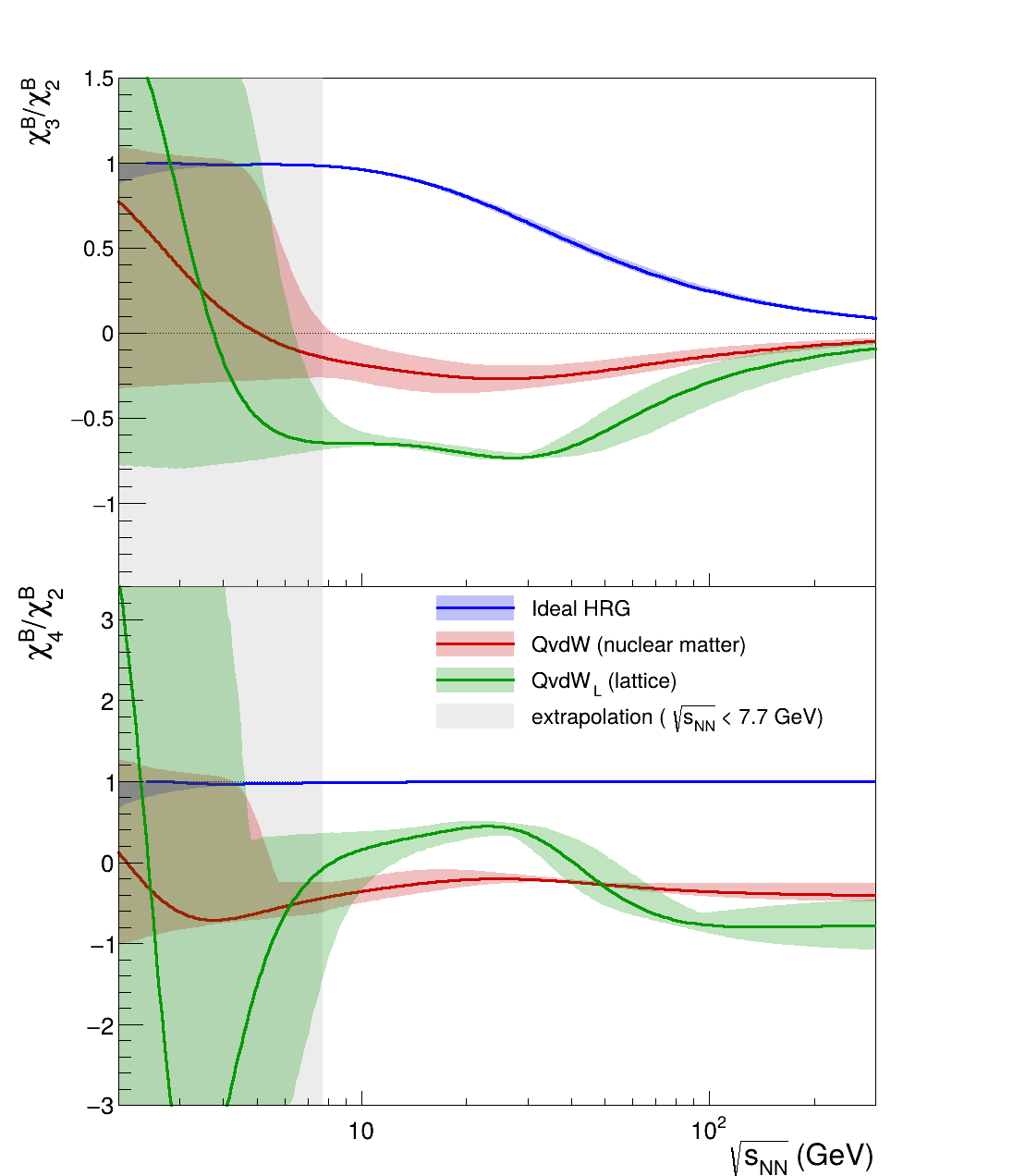}
\caption{Baryon number susceptibility ratios computed on the freeze-out line, and compared for \ihrg (Ideal-BW) and \qvdw  (QvdW-BW) models with the nuclear-matter and lattice (QvdW$_\mathrm{L}$) sets. All cases were performed with Breit-Wigner approaches. Bands: $1.5\sigma$ uncertainty of the freeze-out line. Gray area: extrapolation below $\sqrt{s_{NN}}=7.7$ \gev. The curves are full-phase-space grand-canonical baryon susceptibilities, not finite-acceptance net-proton cumulants.}
\label{fig:FO_chi.png}
\end{figure}

At high energy, when $\mu_B$ is low ($\mu_B\to0$), the production of the baryon-antibaryon pair is symmetric, so all models show \xixit going to zero. 
In the \ihrg, the ratio is always positive. However, in the \qvdw model, the sign changes around the transition line: the susceptibility ratio is negative for almost all freeze-out regions and becomes positive in the gas-phase region, taking large values due to fluctuations. Above the critical point of the model, the susceptibility is close to zero.
The fourth order divided by the second order, $\chi_B^4/\chi^2_B$, remains close to one in the \ihrg model (bottom left), which is the expected value if the baryon number distribution follows a Skellam distribution, which describes the case where there is no correlation between the baryon and antibaryon.
In the \qvdw model (bottom middle),
$\chi_B^4/\chi^2_B$ is negative in the central region above the critical point and decreases rapidly as the critical point approaches. Below the critical point near the transition line, fluctuations and susceptibility increase. As we move away from the critical point, the susceptibility approaches unity at low temperatures; at high temperatures and low $\mu_B$, instead, the repulsive interactions give $\xixic<1$, and even negative values along the freeze-out line (Fig.~\ref{fig:FO_chi.png}). As expected, the critical point has a stronger influence on the fourth-order susceptibility. The same structure appears for the lattice set (right column), but it is shifted to the critical point at $T_c=58.2$~MeV and $\mu_{B,c}=733.8$~MeV and it extends much further along the freeze-out region: the bands of large positive and negative \xixic reach $T\gtrsim 120$~MeV and cross the fitted freeze-out line at $\mu_B\approx 0.45$--$0.55$ \gev. Therefore, with the lattice set, critical effects are visible along the fitted freeze-out line, even though its closest distance to the critical point in the $T$--$\mu_B$ plane is $\approx34$~MeV.\\

Susceptibility ratios as a function of collision energy, along the freeze-out line, are shown in Fig.~\ref{fig:FO_chi.png}, top for $\chi^3_B/\chi^2_B$  and  $\chi^4_B/\chi^2_B$ (bottom), where each panel compares the ideal \hrg,  without baryon and antibaryon interactions, with the case \qvdw, which includes interactions, for the nuclear-matter and lattice sets. Note that all cases were computed using the resonance hadron gas with Breit-Wigner approaches. In both ratios, the case with baryon interactions shows a sharp decrease in magnitude,  with the sign change reflecting the sensitivity to interaction-driven physics (a sign change alone does not establish a phase transition), more pronounced in $\chi^4_B/\chi^2_B$. In the ideal \hrg,  in the Boltzmann approximation and neglecting the small contribution of $\mu_Q$ and $\mu_S$ to the baryon chemical potentials, $\chi^4_B/\chi^2_B=1$ and $\chi^3_B/\chi^2_B=\tanh(\mu_B/T)$~\cite{Karsch:2010ck}, which goes from $\approx1$ at low energy to $\approx0.1$ at 200 \gev. Below $\sqrt{s_{NN}}=7.7$~GeV (gray area), the curves are extrapolations of the fitted lines, and their bands become very wide.

\begin{figure}[!hbt]\centering
\includegraphics[width=1.\linewidth]{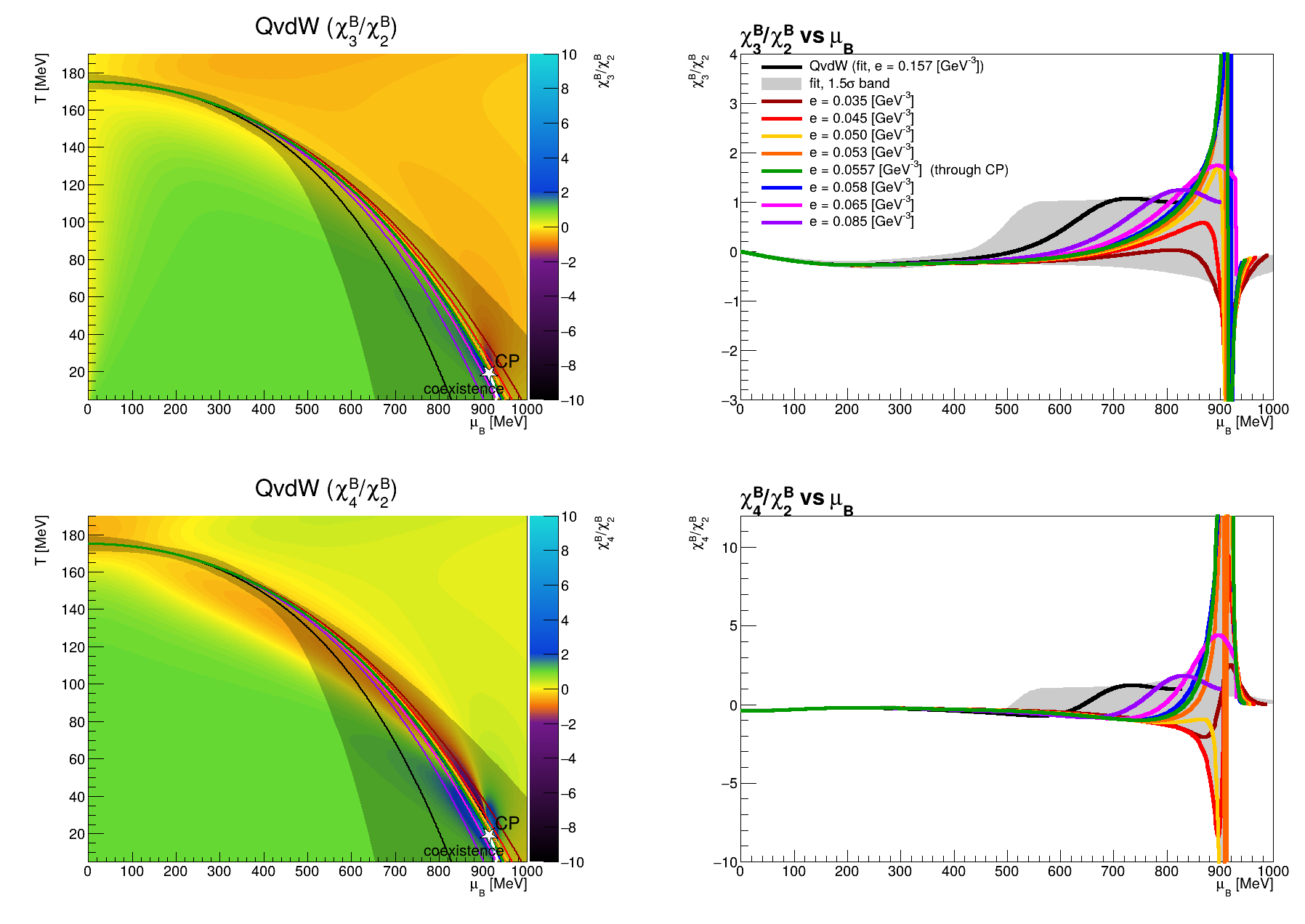}
\caption{Baryon number susceptibility ratios on the $T-\mu_B$ phase space,  computed using the \qvdwbw model with the nuclear-matter set (left column). Susceptibility ratios as a function of $\mu_B$ are also shown (right column). Different hypothetical ``freeze-out'' lines correspond to an approach to the critical point, obtained by varying $e$ in Eq.~\eqref{eq:freeze2}; the trajectory with $e\simeq0.0557$ \gev$^{-3}$ passes through it. Gray band: $1.5\sigma$ band of the fitted line ($e= 0.157$ \gev$^{-3}$).}
\label{fig:MOF_ChiB.png}
\end{figure}

\begin{figure}[!h]\centering
\includegraphics[width=1.\linewidth]{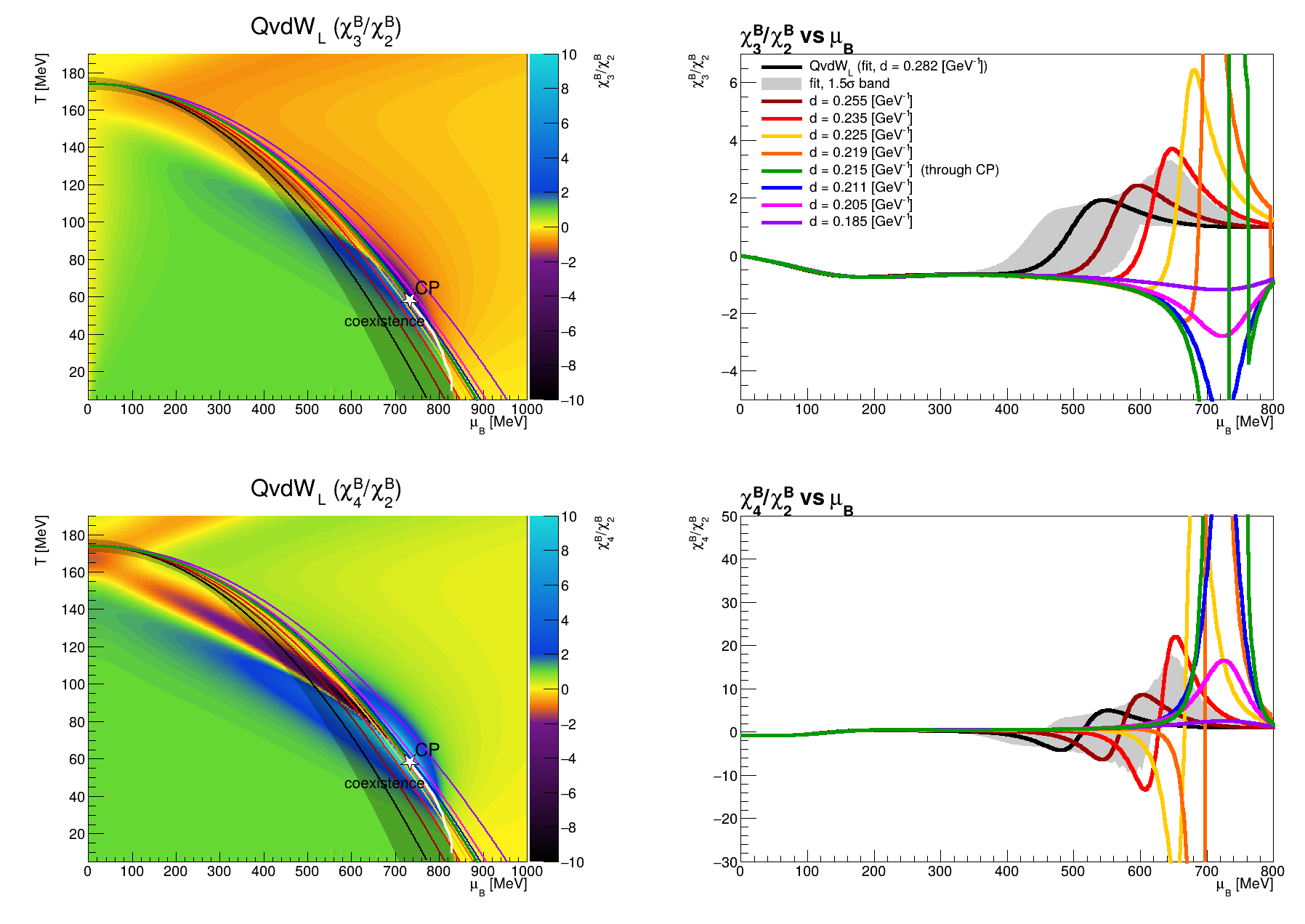}
\caption{Same as Fig.~\ref{fig:MOF_ChiB.png}, for the lattice set (\qvdwl); the critical point shown is that of the QVdW-HRG model with lattice-constrained parameters, not a lattice-\qcd result. Susceptibility ratios for \xixit (top) and \xixic (bottom).  Hypothetical trajectories obtained by varying the parameter $d$ of Eq.~\eqref{eq:freeze2}: a smaller $d$ brings the trajectory closer to the critical point of the model, which it crosses at $d\simeq0.215$ \gev$^{-1}$. Gray band: $1.5\sigma$ band of the fitted line ($d=\blu{0.282}$ \gev$^{-1}$).}
\label{fig:Exp_Chi_2_m.png}
\end{figure}

The effects of the transition at a critical point are most evident in the third and fourth-order baryon number susceptibilities, although along the fitted freeze-out line the values remain moderate in the measured energy range, $7.7\leq\sqrt{s_{NN}}\leq200$ \gev: $-0.27\lesssim\xixit<0$ and $-0.5\lesssim\xixic\lesssim-0.2$ for the nuclear-matter set, and $-0.75\lesssim\xixit<0$ and $-0.8\lesssim\xixic\lesssim0.45$ for the lattice set, compared with those found when the trajectory approaches the critical point (where $|\xixit|$ and $|\xixic|$ become larger than 3 and 10, respectively, Figs.~\ref{fig:MOF_ChiB.png} and~\ref{fig:Exp_Chi_2_m.png}); this behavior is a function of the distance between the freeze-out line and the critical point, which can reduce or increase the critical effects. In reality, we do not know the distance between the freeze-out line and the critical point. However, we can perform a sensitivity analysis of the susceptibilities by modifying the freeze-out parametrization values. The modified lines are hypothetical trajectories: apart from the fitted line, they are not constrained by the data, and we use them only to quantify how the ratios respond to the distance to the critical point of the model. Table~\ref{table:sets} compares the parameter value needed to reach the critical point with the fitted one. Table~\ref{table:tray} lists, for each trajectory, the minimum distance to the critical point in the $(\mu_B,T)$ plane and the closest approach point.

Figure~\ref{fig:MOF_ChiB.png} shows the different freeze-out lines in the phase diagram for \xixit (top left) and \xixic (bottom left)  for the nuclear-matter set. Specifically, we varied the parameter $e$ of Eq.~\eqref{eq:freeze2} from its fitted value, $e= 0.157$ \gev$^{-3}$, to 0.085, 0.065, 0.058, 0.0557, 0.053, 0.050, 0.045, and 0.035 \gev$^{-3}$ while keeping the other parameters fixed as in the \qvdwbw model. We made this change because $e$ is the highest-order coefficient and controls the polynomial decrease. All these values lie within $1\sigma$ of the fitted $e$ (Table~\ref{table:fit-params}), {\it i.e.}, the present data, which constrain the line only up to $\mu_B\approx0.44$~GeV, cannot exclude a freeze-out line passing close to the critical point of the model at $\mu_B\approx0.9$ \gev.

As shown, as the $e$ parameter decreases, the freeze-out line approaches the critical point, and the susceptibility ratios shift their minima and maxima toward the critical $\mu_B$ (right column). The upper and lower right figures show clear and drastic changes in the behavior of the susceptibility ratios for the freeze-out lines before and after crossing the critical point, which occurs at $e\simeq0.0557$ \gev$^{-3}$.   In both susceptibilities, if the freeze-out line is not sufficiently close to the critical point, some effects are diminished or absent, including the magnitudes of the maxima and minima.

The same sensitivity analysis is shown in Fig.~\ref{fig:Exp_Chi_2_m.png} for the lattice set. In this case, the fitted quartic coefficient is compatible with zero, $e=0.0004\pm0.048$ \gev$^{-3}$, so a smaller $e$ would become negative and make $T(\mu_B)$ bend upward at large $\mu_B$. We therefore vary the quadratic coefficient $d$ instead, from its fitted value $d= 0.282$ \gev$^{-1}$ to 0.255, 0.235, 0.225, 0.219, 0.215, 0.211, 0.205, and 0.185 \gev$^{-1}$; the trajectory with $d\simeq0.215$ \gev$^{-1}$ passes through the critical point, about $2\sigma$ away from the fitted value. Along the fitted line, \xixit already shows a maximum, and \xixic oscillates. As $d$ decreases, these extrema grow and move toward $\mu_{B,c}$, until they diverge for the trajectories that reach the critical point or the coexistence line. Because the critical point of the lattice set lies at higher $T$ and lower $\mu_B$, the critical effects appear closer to the region explored by the data than for the nuclear-matter set.

\section{Baryon number approaches}\label{Sec-BApproach}
Experimentally, net-proton fluctuations are commonly used as a proxy for net-baryon fluctuations because event-by-event neutron measurements are generally unavailable. However, the quantitative relation between measured proton cumulants and conserved net-baryon cumulants is affected by global baryon-number conservation, finite experimental acceptance, isospin randomization, resonance decays, and other dynamical effects~\cite{Kitazawa:2012at}. This work isolates only one particular aspect of this problem: the sensitivity to which baryonic species are included.
Global baryon-number conservation modifies the cumulants of the net-proton distribution~\cite{Bzdak:2012an}, and baryon charge conservation plays an important role in fluctuation measurements~\cite{Pruneau:2019baa}. Fluctuations and correlations are sensitive probes of the phase structure. The susceptibility ratios as a function of pseudorapidity differ  for net protons from those for net baryons~\cite{Koch:2025cog}, so it is important to include most baryons when measuring fluctuations.

\begin{figure}[!ht]\centering
\includegraphics[width=1.\linewidth]{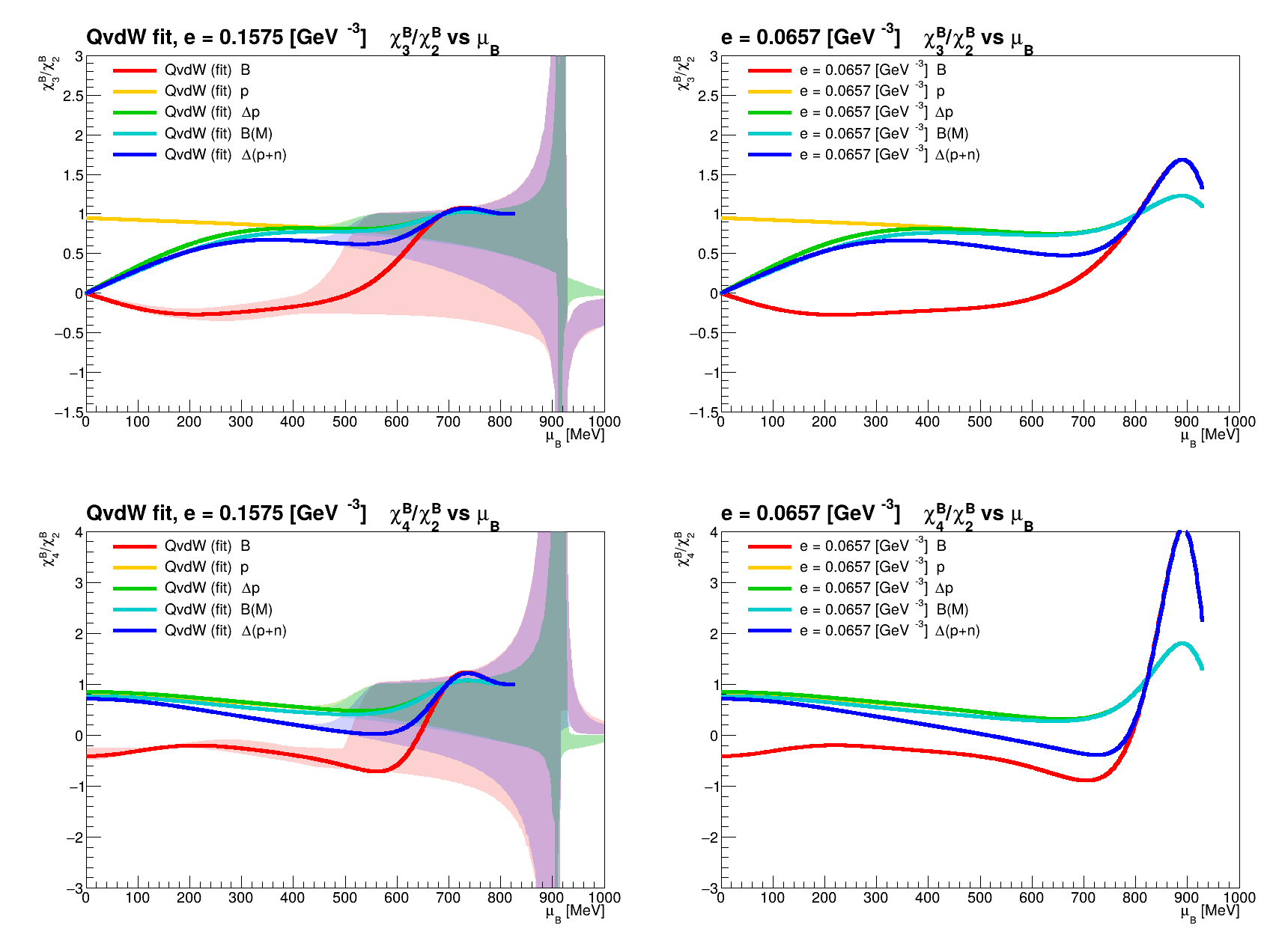}
\caption{Susceptibility ratios $\chi_3^X/\chi_2^X$ (top) and $\chi_4^X/\chi_2^X$ (bottom) of the baryon-number proxies, Eq.~\eqref{eq:proxy}, using the \qvdw model with the nuclear-matter set: all baryons ($B$); protons only ($p$); net protons ($\Delta p$); net baryon number of $p$, $\Lambda$, $\Xi^-$ and their antiparticles ($B(M)$);  net protons plus net neutrons ($\Delta(p+n)$), each distribution was generated for different baryon number proxies, in two different ``freeze-out'' lines, given by Eq.~\eqref{eq:freeze2} (left column, with its $1.5\sigma$ bands), and when in that equation, the parameter $e=0.065$ \gev$^{-3}$ (right column).}
\label{fig:Exp_Chi_2.png}
\end{figure}

\begin{figure}[!h]\centering
\includegraphics[width=1.\linewidth]{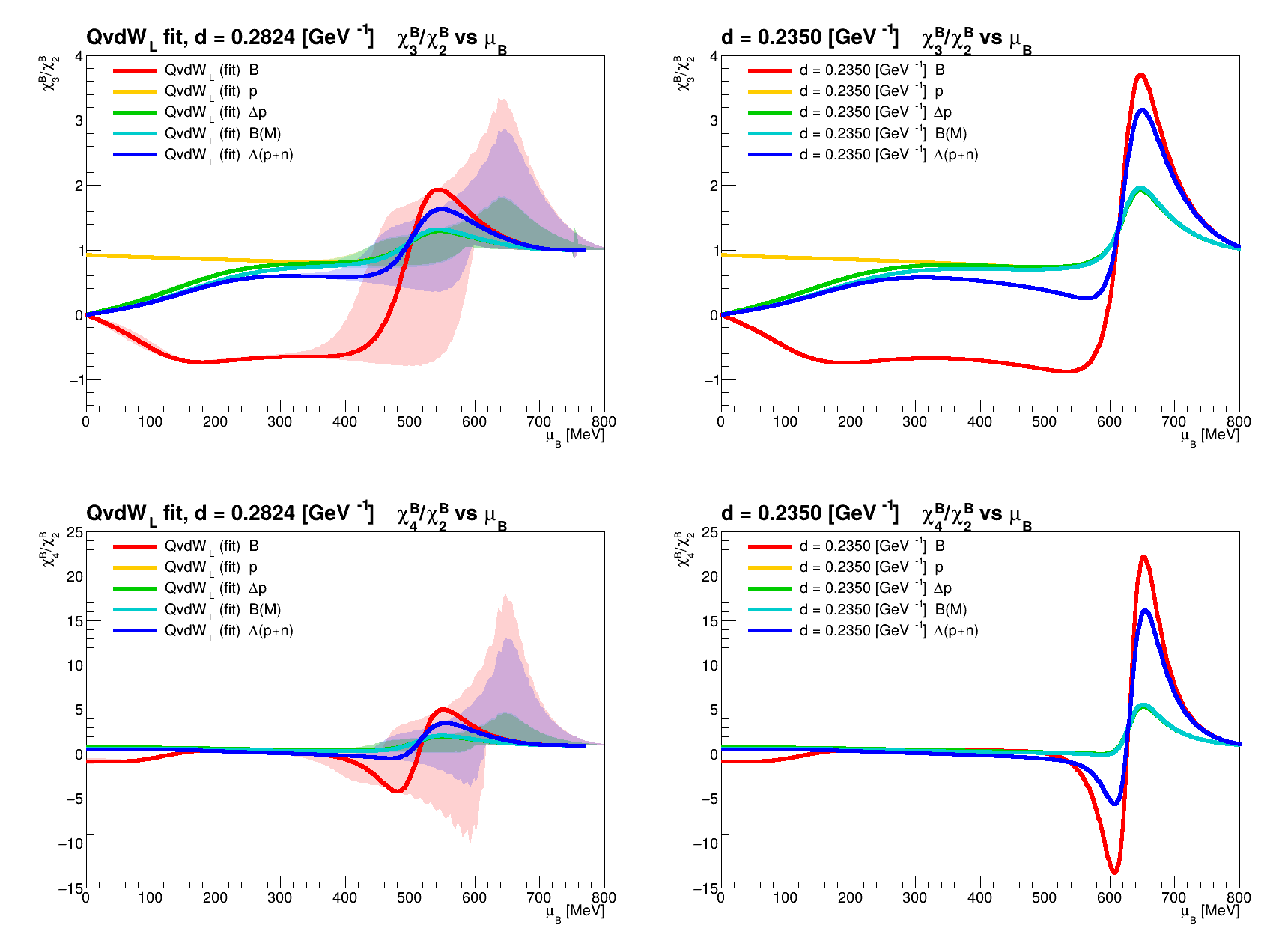}
\caption{Same as Fig.~\ref{fig:Exp_Chi_2.png}, for the lattice set (\qvdwl). Susceptibility ratios \xixit (top left) and \xixic (bottom left) for different baryon number approaches, computed along the fitted freeze-out line with its $1.5\sigma$ bands. We compute the same ratio with the freeze-out line close to the critical point, $d=0.235$ \gev$^{-1}$ (right column).}\label{fig:Exp_Chi_2_n.png}
\end{figure}

Experimental measurements of the total baryon number are difficult because event-by-event measurements of neutral baryons, such as neutrons, in the relevant acceptance are challenging. In these cases, the total baryon number is approximated using net-proton distributions, as protons are the most abundant charged baryons, especially at low collision energy. This approximation can be improved by using additional measured baryons, such as $\Lambda$ and $\Xi$; it is therefore crucial to study differences in the conserved-charge susceptibility ratios across different proxies and determine whether these differences are sensitive to the critical point.
To compute the susceptibilities of a proxy $X$, defined as the number $N_X=\sum_{i\in\mathcal{S}_X}q_i^X N_i$ carried by a set $\mathcal{S}_X$ of hadron species with charges $q_i^X$, we introduce an auxiliary chemical potential $\mu_X$ that couples only to these species, $\mu_i\to\mu_i+q_i^X\mu_X$ for $i\in\mathcal{S}_X$, and compute
\begin{equation}\label{eq:proxy}
\chi_n^X=\left.\frac{\partial^n(p/T^4)}{\partial(\mu_X/T)^n}\right|_{\mu_X=0}=\frac{C_n^X}{VT^3},
\end{equation}
at the $(T,\mu_B,\mu_Q,\mu_S)$ of the freeze-out line. The derivatives are taken at fixed $T$, $\mu_B$, $\mu_Q$, and $\mu_S$, so $\chi_n^X$ are the grand-canonical cumulants of $N_X$ in the full phase space. In the \qvdw model, the correlations induced by the interactions between the species in $\mathcal{S}_X$ and the remaining baryons are included. The cumulants are computed with primordial multiplicities, i.e., without the contribution of resonance decays. For the total baryon number, $\mathcal{S}_X$ contains all baryons and antibaryons with $q_i^X=B_i$, and Eq.~\eqref{eq:proxy} reduces to the definition of $\chi_n^B$. Thus, only for $X=B$ is $\chi_n^X$ the susceptibility of a conserved charge; for the other proxies, $\chi_n^X$ are cumulants of particle subsets (partial susceptibilities), which mimic the experimentally accessible proxies. For brevity, we refer to all of them as susceptibility ratios of the corresponding proxy.
 We compute the baryon-number susceptibility ratios for different proxies using the \qvdw model and plot them as a function of $\mu_B$ in Fig.~\ref{fig:Exp_Chi_2.png} for the nuclear-matter set and in Fig.~\ref{fig:Exp_Chi_2_n.png} for the lattice set.

 Different distributions correspond to different approaches to baryon number: all baryons (\qvdw $B$); only protons (\qvdw $p$); net-proton multiplicity (\qvdw $\Delta p$); the baryon number computed from the set of measured baryons, namely the $p$, $\bar{p}$, $\Lambda$, $\bar{\Lambda}$, and $\Xi^\pm$ (\qvdw $B(M)$); and net-proton plus net neutrons (\qvdw $\Delta (p+n)$), all of them are shown on the top left for the \xixit and bottom left for \xixic. The right column shows the same susceptibility ratios for specific cases, where $e= 0.065$ \gev$^{-3}$ in Eq. \eqref{eq:freeze2}. These correspond to the freeze-out line that approaches the critical point for chemical potentials below those associated with the critical point.
 In the cases of the proton number, net-proton multiplicity, and selected measurable baryons, the susceptibilities are almost the same at low energies (high $\mu_B$), where antibaryons and hyperons are scarce, and differ slightly at higher energies, and the critical behavior is reduced, losing the change of sign in the middle region. The neutron-plus-proton proxy of the baryon number is more sensitive at critical baryon chemical potential: at large $\mu_B$ ($\gtrsim0.7$ \gev) it coincides with the total baryon number, and near the critical point (right column) it reproduces the enhancement of $B$, $\xixit\approx1.7$ and $\xixic\approx4$, while $\Delta p$ and $B(M)$ reach only $\approx1.2$ and $\approx1.8$. At lower $\mu_B$ (higher energies), instead, $\Delta(p+n)$ stays close to the other proxies and does not reproduce the negative values of the total baryon number; there,  hyperons and baryonic resonances, which are absent from all the proxies at the primordial level, carry a sizable part of the baryon fluctuations. The sensitivity of the susceptibilities also depends on kinematic variables such as transverse momentum or pseudorapidity region, as discussed elsewhere~\cite{Pruneau:2019baa,Vovchenko:2020kwg}.

Figure~\ref{fig:Exp_Chi_2_n.png} shows the susceptibility ratios for different approaches to baryon number with the lattice set for \xixit (top left) and \xixic (bottom left).

These ratios, computed with the freeze-out line extracted from data, show a peak around $\mu_B \approx 0.55$ \gev, below the critical baryon chemical potential ($\mu_{B,c}=733.8$~MeV), where the ratios are strongly enhanced. Note that this maximum lies slightly beyond the upper limit of $\mu_B$ reachable at physical collision energies with this parametrization ($\mu_B\approx0.53$~\gev, Sec.~\ref{Sec-FO}).
Another consequence is that the maximum is a function of the baryon number approach; it is bigger for all possible baryons and lower for only protons, and in the middle is the case of protons plus neutrons: $\xixit\approx1.9$, $1.6$, and $1.3$ for $B$, $\Delta(p+n)$, and $\Delta p$, respectively.
The same ratios computed for a freeze-out line close to the critical point, with the parameter $d=0.235$ \gev$^{-1}$, are shown in the right column of the figure. One can observe the drastic changes near the critical point, with remarkable behavior for the protons-plus-neutrons proxy of the baryon number: 
$\Delta(p+n)$ captures most of the enhancement of $B$ (maxima of $\xixic\approx16$ and $\approx22$, respectively), whereas $\Delta p$ and $B(M)$ reach only $\approx5.5$. In contrast with the nuclear-matter set, $\Delta(p+n)$ does not coincide with $B$ near this critical point because at $T\approx60$--$100$ MeV hyperons and baryonic resonances contribute appreciably to the baryon number.

\subsection{Comparison with STAR net-proton cumulants}\label{Sec-STAR}

\begin{figure}[!h]\centering
\includegraphics[width=1.\linewidth]{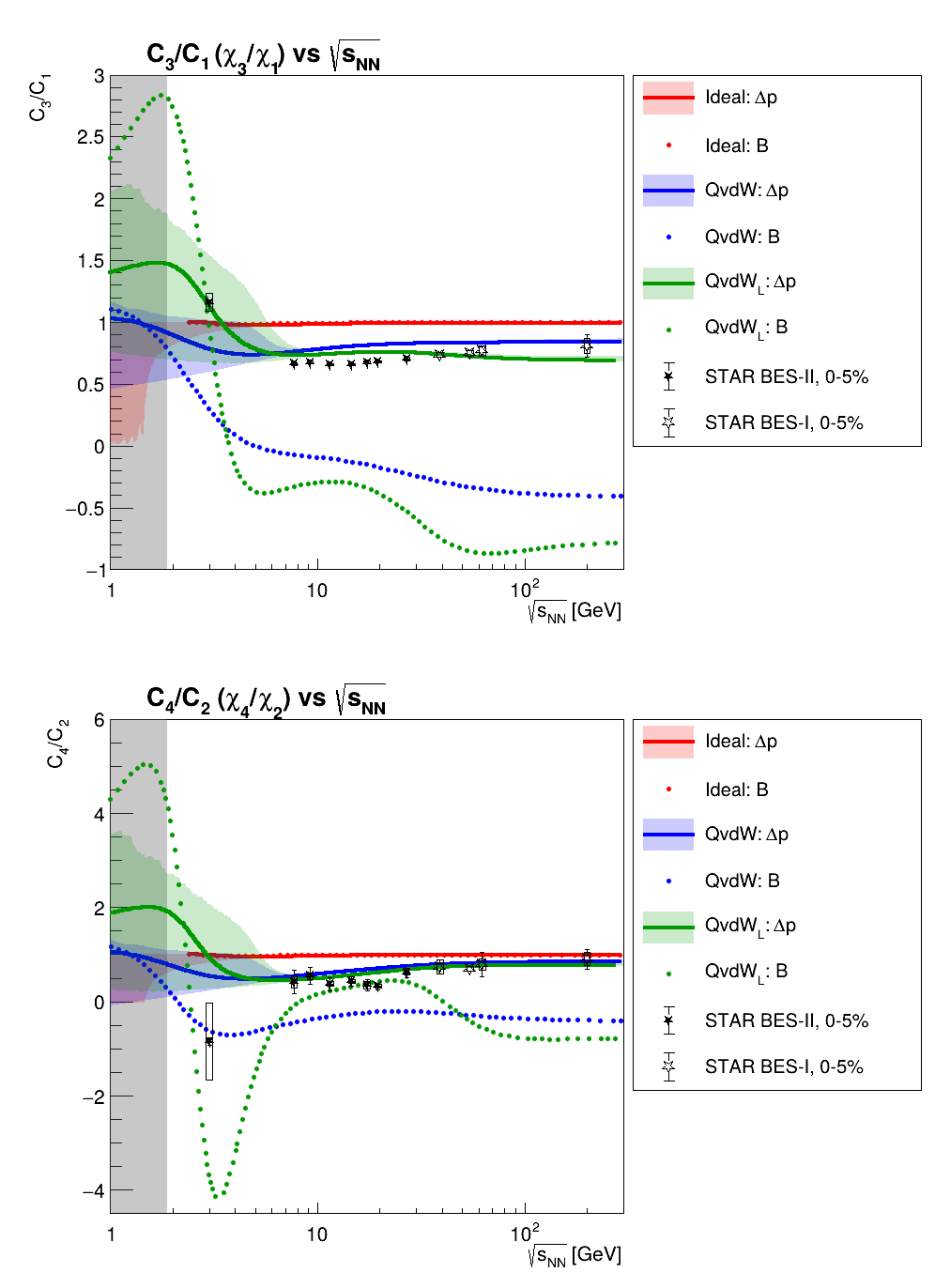}
\caption{ Cumulant ratios $C_3/C_1$ (top) and $C_4/C_2$ (bottom) along the fitted freeze-out lines, for the net-proton proxy ($\Delta p$, solid lines with $1.5\sigma$ bands) and the total baryon number ($B$, dotted lines). We compare both cases with different analyzed models using STAR data for 0--5\% central Au+Au collisions~\cite{STAR:2025zdq,STAR:2021iop}\blu{\cite{STAR:2021fge}}. Dark gray area: $\sqrt{s_{NN}}<2m_N$.}\label{fig:Comp_STAR}
\end{figure}

The models studied, with different baryon-baryon interaction strengths and different proxies for the net baryon number, can be compared qualitatively with the net-proton cumulants measured by STAR. Figure~\ref{fig:Comp_STAR} shows the cumulant ratios $C_3/C_1=(\chi_3/\chi_1)$ (top) and $C_4/C_2=\chi_4/\chi_2$ (bottom) computed along the fitted freeze-out line of each model, for the net-proton proxy ($\Delta p$, solid lines with $1.5\sigma$ bands) and for the total baryon number ($B$, dotted lines), together with the STAR data for 0--5\% central Au+Au collisions from BES-II (7.7--27 \gev) and BES-I (39--200 \gev)~\cite{STAR:2025zdq,STAR:2021iop}, and the measurement at 3~\gev~\cite{STAR:2021fge}, as a function of collision energy. We observe different behaviors. First, the ideal \hrg gives $C_3/C_1=C_4/C_2=1$ for both $\Delta p$ and $B$, as expected for a Skellam distribution\grn{~\cite{Karsch:2010ck}}, above the measured values. Second, with baryon-baryon interactions and the net-proton proxy, both interaction sets give $C_3/C_1\approx0.7$--$0.85$ and $C_4/C_2\approx0.5$--$0.9$ between 7.7 and 200 \gev, slowly increasing with energy, and follow the trend of the data ($C_3/C_1\approx0.66$--$0.81$, $C_4/C_2\approx0.33$--$0.90$  in the same energy range); below $\sim5$ \gev, where the lines are extrapolated, these curves rise again. Third, when the total baryon number of the same interacting models is used, $C_3/C_1$ becomes negative above $\sqrt{s_{NN}}\approx4$~\gev and $C_4/C_2$ departs strongly from the data, in clear disagreement with the measurements. For the lattice set, $C_4/C_2$ of the total baryon number reaches a minimum of $\approx-4$ at $\sqrt{s_{NN}}\approx3.3$ \gev and becomes positive again below $\approx2.5$ \gev, close to the threshold $\sqrt{s_{NN}}=2m_N$ (dark gray area). For reference, STAR measured $C_4/C_2=-0.85\pm0.09\,(\mathrm{stat})\pm0.82\,(\mathrm{syst})$ for protons at $\sqrt{s_{NN}}=3$ \gev~\cite{STAR:2021fge}; since this suppression is attributed to baryon-number conservation, which is not included in our grand-canonical calculation, the comparison at this energy is particularly limited.
Thus, within the present models, the choice of proxy changes the ratios more than the choice of interaction set, and the agreement obtained with the net-proton proxy should not be taken as evidence of critical behavior. The comparison is only qualitative: the data are measured in a limited acceptance ($|y|<0.5$, $0.4<p_T<2$ \gev/$c$) and are affected by global baryon-number conservation and volume fluctuations, whereas the model gives grand-canonical cumulants in the full phase space, without resonance decays.

\section{Conclusions}\label{Sec-Conclusion}
Using Thermal-FIST
we analyzed experimental multiplicity data from STAR at different energies to compute the thermodynamic properties of the system formed in heavy-ion collisions.
The analysis used the Hadron Resonance Gas model, with and without van der Waals interactions among baryons, with two interaction sets: one fixed by nuclear-matter properties and one constrained by lattice-\qcd thermodynamics.
Our analysis shows that the model with baryon-baryon interactions exhibits a first-order liquid-gas phase transition that terminates at a critical point at $T_c=19.0$~MeV and $\mu_{B,c}=914.8$~MeV for the nuclear-matter set, and at $T_c=58.2$~MeV and $\mu_{B,c}=733.8$~MeV for the lattice set.
The STAR data analysis allows us to obtain a parametric form of the freeze-out line in phase space for each model, and propagate the error up to 1.5 $\sigma$'s to explore the behavior of susceptibility ratios: \xixit and \xixic at unavailable energies.
These susceptibility ratios, computed along the fitted freeze-out lines, with their uncertainty bands, and along hypothetical freeze-out lines,
revealed strong dependence on the proximity to the critical point of the model. The susceptibility fluctuates more as the freeze-out line approaches the critical point. For the nuclear-matter set, a trajectory through the critical point is within $1\sigma$ of the fitted line, but the critical point lies at $\mu_B\approx0.9$ \gev, far beyond the region constrained by the data; for the lattice set, the trajectory through the critical point is $\approx1.9\sigma$ away, but critical effects are already visible along the fitted line, in its extrapolated part ($\mu_B\gtrsim0.45$~\gev).

We investigate sensitivity in the susceptibility ratios computed for different baryon-number proxies around the critical point for the two interaction sets.
In both cases, the susceptibility ratios change drastically as the freeze-out line approaches the critical point.

Within our calculation, the net-proton proxy and the proxy built from the measured baryons largely miss the critical enhancement of the net-baryon ratios.
Adding neutrons recovers most of it near the critical point of the nuclear-matter set, where the contribution of the other baryons is found to be small; near the critical point of the lattice set, and at higher energies, hyperons and baryonic resonances also contribute appreciably.

The difference between the two interaction sets allows us to explore the sensitivity of the susceptibilities over a wider phase-space region. Our analysis shows stronger fluctuations in the susceptibilities computed with interactions fitted to describe Lattice \qcd than those obtained with the nuclear-matter set.

Finally, a qualitative comparison with the STAR net-proton cumulant ratios shows that the interacting models with the net-proton proxy follow the data trend between 7.7 and 200 \gev, whereas the total net-baryon ratios of the same models do not. A quantitative comparison would require including acceptance cuts, global baryon-number conservation, resonance decays, and non-equilibrium effects, which are beyond the scope of this work.

\begin{acknowledgments}
This work was partially funded by DGAPA-PAPIIT AG100826 and SECIHTI CBF-2026-465 projects.
\end{acknowledgments}

\bibliography{sample}


\end{document}